\documentclass[10pt]{article}
\usepackage[margin=1in]{geometry}
\usepackage[square,numbers,sort&compress]{natbib}
\usepackage[hidelinks]{hyperref}
\usepackage{amsmath,amssymb,bm,mathtools}
\usepackage[T1]{fontenc}
\usepackage{lmodern,microtype,titlesec,graphicx}
\usepackage{array}

\titleformat{\section}{\normalfont\normalsize\bfseries}{\thesection.}{1em}{}

\let\originalbibitemNoStop\bibitemNoStop
\renewcommand{\bibitemNoStop}{\unskip\originalbibitemNoStop}

\begin{document}
\begin{center}
{\normalsize\bfseries Information Thermodynamics of Electronic Frequency and Phase Synchronization\par}
\vspace{0.8em}

{\normalsize Donhee Ham$^{*}$\par}
\vspace{0.3em}
{\small John A. Paulson School of Engineering and Applied Sciences,\\
Harvard University, Cambridge, MA, USA\par}
\vspace{0.3em}

{\small $^{*}$Corresponding author: donhee@seas.harvard.edu\par}

\end{center}

\begin{abstract}
\noindent We recently showed that when two electronic clocks tick at the same frequency, timekeeping precision can be transferred from the more precise clock to the less precise one through the acquisition of mutual information between their phases, and that this information can be acquired at the Landauer limit. What happens when the two clocks initially operate on different timescales? If the ticking frequency of the less precise clock is made tunable, their timescales can be brought into alignment through feedback, establishing the dynamical conditions necessary for mutual information acquisition between their phases. Here we show that aligning the timescales is thermodynamically irreversible, even in the limit of arbitrarily slow synchronization, whereas the acquisition of mutual information between the phases can itself be reversible. Remarkably, the thermodynamic cost of bringing the two clocks to the same timescale can far exceed that of acquiring the mutual information itself between their phases. Our findings highlight the importance of distinguishing the thermodynamic cost of acquiring information from that of making its acquisition physically possible.
\end{abstract}

\noindent Resonator-based self-sustained electronic oscillators combine resonators with active circuits that compensate for resonator losses, autonomously generating and sustaining periodic electrical signals. They are timekeepers in electronic systems, ranging from digital computation to wireless and wireline communication \cite{LeeBook, RazaviBook, Ham2001, Andress2005}. Because the phase of any oscillator undergoes diffusion due to thermal noise, it has limited timekeeping precision and gradually loses its initial timing information, despite its indefinitely sustained oscillation. An oscillator with a smaller phase diffusion constant is more precise and loses its timing information more slowly.

A common practice is to phase-lock a less precise oscillator (which we call `our oscillator') to a much more precise reference oscillator \cite{LeeBook, RazaviBook}, so that their phases are aligned and our oscillator inherits the much slower phase diffusion of the reference oscillator, improving its timekeeping precision. One focus of our recent paper \cite{HamTimekeeping} was the thermodynamic structure underlying this transfer of timekeeping precision. We showed that establishing phase alignment reduces the system entropy $S_1$ of the oscillator pair {\it operating at the same frequency} ($\Delta S_1 < 0$), and this system entropy reduction entirely corresponds to the mutual information $I$ acquired between the two oscillator phases (thus gaining mutual information delays the loss of timing information). Furthermore, in the quasistatic limit, the system entropy reduction is exactly compensated by the increase in the environmental entropy $S_2$---the thermodynamic cost---incurred by the phase-alignment dynamics. Thus, the mutual information is acquired at the Landauer limit. This information thermodynamics is captured by the following equality: 
\begin{equation}
k_\mathrm{B}I=-\Delta S_1=\Delta S_2
\qquad\text{(phase locking at the same frequency)}.
\label{Arietta}
\end{equation}

In reality, whereas the reference oscillator, in addition to its slow phase diffusion, has a well-defined frequency that serves as our target frequency, the frequency of our oscillator is subject to fabrication variability and is characterized by a probability distribution whose mean is generally offset from the target frequency (detuning) and whose spread represents frequency uncertainty. In practice, therefore, our oscillator is designed to have a tunable frequency near the target frequency and is locked to the reference oscillator not only to align their phases but also to synchronize their frequencies (frequency synchronization is, in fact, a prerequisite for phase alignment). This phase locking with frequency synchronization has three effects in our oscillator:
\begin{itemize}
\setlength{\topsep}{0pt}
\setlength{\itemsep}{-3pt}
\setlength{\parsep}{0pt}
\item \textbf{Phase alignment:} Inheritance of the reference's slow phase diffusion (better timekeeping precision).
\item \textbf{Frequency synchronization (first effect):} Elimination of frequency detuning.
\item \textbf{Frequency synchronization (second effect):} Reduction of frequency uncertainty.
\end{itemize}

Here we examine the information thermodynamics of this phase locking with frequency synchronization. We show that the Landauer equality of Eq. (\ref{Arietta}) is unattainable, giving way to the following inequality:
\begin{equation}
k_\mathrm{B}I<-\Delta S_1<\Delta S_2
\qquad\text{(phase locking with frequency synchronization)}.
\label{Appassionata}
\end{equation}
We quantify the departure from equality exactly and reveal the rich physical structure underlying it. The first inequality arises because both phase alignment and frequency uncertainty reduction (frequency synchronization, second effect) reduce the system entropy, whereas only phase alignment leads to the acquisition of mutual information between the two oscillators. Frequency detuning removal (frequency synchronization, first effect) has no role here. The second inequality reveals that phase locking with frequency synchronization is thermodynamically irreversible, even in the limit of arbitrarily slow locking. Here, phase alignment and both effects of frequency synchronization all incur a combined thermodynamic cost of $\Delta S_2$, but only phase alignment can be reversible. Remarkably, the thermodynamic cost of frequency synchronization can far exceed that of phase alignment for acquiring mutual information: since frequency synchronization is a prerequisite for phase alignment, laying the dynamical groundwork for acquiring mutual information can be far more costly than acquiring the information itself. 

From a broader perspective, the interplay between information and thermodynamics is a fundamental subject and has been explored extensively \cite{LandauerIBM,Parrondo,Sagawa,SagawaUeda2009,Zulkowski2014,Berut2012,Jun2014,SagawaUeda2012,HorowitzEsposito2014,Koski2015,Paneru2018,Huber2015,Bruschi2015,Ouldridge2017,Chudak,BaratoSeifert2014,BaratoHartichSeifert2013}. Our very recent work \cite{HamTimekeeping,HamBrownian}, building upon this prior body of work and utilizing the methods of stochastic thermodynamics \cite{Sekimoto,Hatano,Seifert0,Seifert}, has opened up a new avenue for exploring this interplay in electronic timekeeping, addressing the nature, acquisition, and retention of information and their thermodynamic implications in the context of temporal order generation and transfer. The present work extends this exploration to the transfer of temporal order between active clocks with initially distinct timescales, revealing a richer interplay between information, dynamics, and thermodynamics. \\

\noindent\textit{\bf Phase locking with frequency synchronization}---When uncoupled, our oscillator and the reference oscillator generate signals proportional to $\cos\theta(t)$ and $\cos\theta_\mathrm{r}(t)$, where $\theta(t)=\omega t+\phi(t)$ and $\theta_\mathrm{r}(t)=\omega_\mathrm{r}t+\phi_\mathrm{r}(t)$ are total phases, $\omega$ and $\omega_\mathrm{r}$ are oscillation frequencies, and $\phi(t)$ and $\phi_\mathrm{r}(t)$ are independently diffusing phases driven by thermal noise \cite{HamTimekeeping,Ham2003}; $\langle\phi^2(t)\rangle=2Dt$ and $\langle\phi_\mathrm{r}^2(t)\rangle=2D_\mathrm{r}t$, where $D$ and $D_\mathrm{r}$ are phase diffusion constants, with $D_\mathrm{r}\ll D$. The total phases thus obey $d\theta=\omega\,dt+\sqrt{2D}\,dW$ and $d\theta_\mathrm{r}=\omega_\mathrm{r}\,dt+\sqrt{2D_\mathrm{r}}\,dW_\mathrm{r}$, where $W$ and $W_\mathrm{r}$ are independent Wiener processes.

\begin{figure}[t]
\centering
\includegraphics[width=0.7\linewidth]{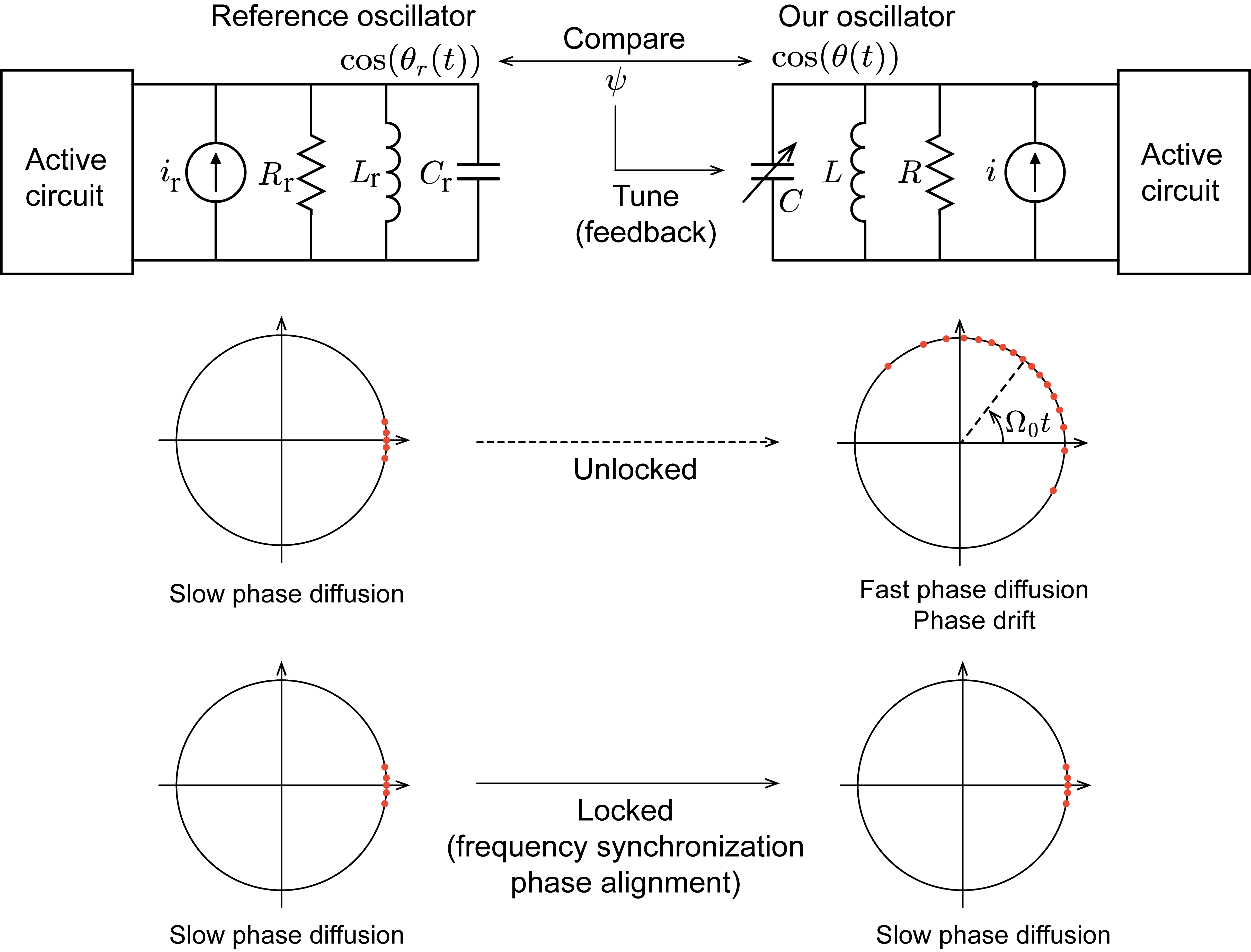}
\caption{\small Phase locking with frequency synchronization by feedback-based frequency tuning, as implemented in phase-locked loops (PLLs). The phases of our oscillator and the reference oscillator are compared, and the frequency of our oscillator is tuned through feedback, using a voltage-tuned capacitor---such as a MOS capacitor or a reverse-biased $pn$-junction diode---in its resonator. To visualize phase diffusion, we depict phase ensembles in the phase space (resonator voltage $V$ and scaled current $I$), viewed in a frame rotating at the reference frequency $\omega_r$. In the unlocked state, the phase ensemble of our oscillator spreads due to phase diffusion and undergoes a mean angular drift of $\Omega_0 t$ due to the initial mean frequency detuning $\Omega_0$. In the locked state, the mean angular drift is eliminated (frequency synchronization, which also reduces frequency uncertainty), and the phases of the two oscillators are closely aligned, with our oscillator inheriting the slow phase diffusion of the reference oscillator.}
\label{fig:locking}
\end{figure}

We now lock our oscillator to the reference oscillator using a phase-locked loop (PLL)---a feedback circuit that detects the relative phase $\psi(t)=\theta(t)-\theta_\mathrm{r}(t)$ between the two oscillators and tunes the frequency of our oscillator $\omega$ accordingly (Fig.~\ref{fig:locking}). Given this tuning during the locking process, our oscillator frequency $\omega$ is actually a function of time, $\omega(t)$. Defining $\Omega(t) \equiv \omega(t)-\omega_\mathrm{r}$, we obtain the following coupled stochastic differential equations governing $\psi(t)$ and $\Omega(t)$ in a simple PLL \cite{Viterbi}, where we have neglected the noise term $-\sqrt{2D_\mathrm{r}}\,dW_\mathrm{r}$ relative to $\sqrt{2D}\,dW$ in the first equation, given $D_\mathrm{r}\ll D$:
\begin{align}
d\psi&=(\Omega-K\sin\psi)dt+\sqrt{2D}\,dW,\label{pllphase}\\
d\Omega&=-\frac{K}{\tau}\sin\psi\,dt.\label{plldetuning}
\end{align}
Equation~(\ref{plldetuning}) describes the aforementioned feedback tuning of $\omega(t)$. Near phase alignment, if the total phase of our oscillator leads that of the reference ($\psi>0$), the feedback decreases $\Omega$ and hence $\omega(t)$, allowing the reference phase to catch up, and vice versa. Here $\tau$ is a time constant characterizing the frequency tuning dynamics. Frequency tuning alone, however, does not ensure phase alignment: at a given instant, the frequency difference may vanish ($\Omega=0$) while the relative phase remains nonzero ($\psi\neq0$). Equation~(\ref{pllphase}), with its restoring term $-K\sin\psi$, acts directly on the relative phase, driving $\psi$ toward zero even when $\Omega=0$, where $K>0$ is the locking strength. Through these complementary actions, both $\psi$ and $\Omega$ settle into distributions centered at zero in the locked steady state, establishing phase alignment with frequency synchronization. Both distributions have nonzero spreads because the phase diffusion constant $D$ of our oscillator is nonzero.

To quantify these spreads, and more generally to determine the stationary probability distributions in the locked steady state, we solve the Fokker--Planck equation associated with Eqs.~(\ref{pllphase}) and (\ref{plldetuning}). We obtain the following joint stationary distribution, regardless of the initial distributions of $\psi$ and $\Omega$:
\begin{equation}
p(\psi,\Omega)=\frac{e^{a\cos\psi}}{2\pi I_0(a)}
\sqrt{\frac{\tau}{2\pi D}}
\exp\left(-\frac{\tau\Omega^2}{2D}\right),
\label{beethoven}
\end{equation}
where $a\equiv K/D$, $I_n$ is the modified Bessel function of the first kind of order $n$, and $\psi$ is wrapped onto $(-\pi,\pi]$. Integrating this joint probability distribution over $\Omega$ and $\psi$ yields, respectively, the von Mises distribution of $\psi$ and the Gaussian distribution of $\Omega$ in the locked steady state:
\begin{equation}
p(\psi)=\frac{e^{a\cos\psi}}{2\pi I_0(a)},
\label{mozart}
\end{equation}
\begin{equation}
p(\Omega)=\sqrt{\frac{\tau}{2\pi D}}
\exp\left(-\frac{\tau\Omega^2}{2D}\right).
\label{bach}
\end{equation}
$p(\psi,\Omega)=p(\psi)p(\Omega)$, i.e., $\psi$ and $\Omega$ are statistically independent in the locked steady state. As expected, both $\psi$ and $\Omega$ have zero mean. The standard deviation of $\Omega$ is $\sigma_\Omega=\sqrt{D/\tau}$, while that of $\psi$ is $\sigma_\psi\simeq\sqrt{1/a}=\sqrt{D/K}$ in the strong-locking regime ($a\gg1$). Practical PLLs are well within this regime, with $a$ ranging from $10^3$ to $10^7$ \cite{HamTimekeeping}. These results are intuitive: stronger phase diffusion of our oscillator (larger $D$) broadens both distributions, stronger phase restoration (larger $K$) narrows the distribution of $\psi$, and slower frequency tuning (larger $\tau$) narrows the distribution of $\Omega$ by making the frequency tuning less responsive to phase fluctuations. To see how small these spreads are, consider a reference frequency of 1 GHz and take representative values of $D=1$ s$^{-1}$, $K=10^5$ s$^{-1}$, and $\tau=20$ $\mu$s. We obtain $\sigma_\psi\simeq 3.2\times10^{-3}$ rad, which is only $0.05\%$ of $2\pi$, and $\sigma_\Omega\simeq2\pi\times36$ rad/s, which is only $3.6\times10^{-6}\%$ of the reference angular frequency. Thus, once locking is established, both the phase and the frequency of our oscillator are aligned with those of the reference, with extremely narrow spreads about them. Phase alignment improves the timekeeping precision of our oscillator by reducing its phase diffusion constant from $D$ to $D_\mathrm{r}$, while frequency synchronization eliminates frequency detuning and reduces frequency uncertainty. \\

\noindent\textit{\bf System entropy $S_1$ and mutual information}---We now calculate how this phase locking with frequency synchronization changes $S_1$, the system entropy of the oscillator pair. The variables $(\theta,\omega)$ and $(\theta_\mathrm{r},\omega_\mathrm{r})$ describe the states of our oscillator and the reference oscillator, respectively. Since $\omega_\mathrm{r}$ is fixed, however, we can use $(\theta,\Omega)$ as the state variables of our oscillator and $\theta_\mathrm{r}$ as the state variable of the reference oscillator. The system entropy $S_1$ is then the joint entropy of $\theta$, $\theta_\mathrm{r}$, and $\Omega$. Using the Shannon--Gibbs expression, we write
\begin{equation}
S_1=-k_\mathrm{B}\int_0^{2\pi}\!d\theta
\int_0^{2\pi}\!d\theta_\mathrm{r}
\int_{-\infty}^{\infty}\!d\Omega\,
p(\theta,\theta_\mathrm{r},\Omega)
\ln p(\theta,\theta_\mathrm{r},\Omega),
\label{systementropy}
\end{equation}
where $p(\theta,\theta_\mathrm{r},\Omega)$ is the joint probability density. We similarly define other entropies, such as $S_1(\theta)$, $S_1(\theta_\mathrm{r})$, $S_1(\psi)$, and $S_1(\Omega)$, using their respective probability densities $p(\theta)$, $p(\theta_\mathrm{r})$, $p(\psi)$, and $p(\Omega)$. Here all phase variables are expressed in their wrapped representations. The change in the system entropy $S_1$ that we seek to calculate is from the unlocked to the locked steady state.

To this end, let us first calculate the changes in phase entropies, $S_1(\theta)$, $S_1(\theta_\mathrm{r})$, and $S_1(\psi)$. When unlocked, $\theta$ and $\theta_\mathrm{r}$ undergo independent diffusion with diffusion constants $D$ and $D_\mathrm{r}$, superimposed on their respective deterministic rotations. Thus, in the unlocked steady state, $\theta$ and $\theta_\mathrm{r}$ are uniformly distributed over a $2\pi$ interval, and so is $\psi=\theta-\theta_\mathrm{r}$, yielding $p(\theta)=p(\theta_\mathrm{r})=p(\psi)=1/(2\pi)$. Accordingly, $S_1(\theta)=S_1(\theta_\mathrm{r})=S_1(\psi)=k_\mathrm{B}\ln(2\pi)$. Upon establishing locking, our oscillator inherits the oscillation frequency and slow phase diffusion of the reference. Therefore, $\theta$ and $\theta_\mathrm{r}$ now undergo slow phase diffusion with the same diffusion constant $D_\mathrm{r}$ superimposed on their common deterministic rotation at $\omega_\mathrm{r}$. Thus, in the locked steady state, $\theta$ and $\theta_\mathrm{r}$ are again uniformly distributed, yielding $S_1(\theta)=S_1(\theta_\mathrm{r})=k_\mathrm{B}\ln(2\pi)$. That is, these two entropies remain unchanged from the unlocked steady state: $\Delta S_1(\theta)=\Delta S_1(\theta_\mathrm{r})=0$. By contrast, $\psi$ becomes sharply localized about zero in the locked steady state [Eq.~(\ref{mozart})]. This change from the uniform distribution in the unlocked steady state, which represents phase alignment, reduces the uncertainty in $\psi$ and thus must reduce $S_1(\psi)$. In fact,
\begin{equation}
\Delta S_1(\psi)
=k_\mathrm{B}\left[\ln I_0(a)-a\frac{I_1(a)}{I_0(a)}\right]<0.
\label{pathetique}
\end{equation}

We now turn to $S_1(\Omega)$. As described earlier, before locking, our oscillator frequency $\omega$ has a probability distribution due to fabrication variability, which we assume to be Gaussian with mean $\omega_0$ and standard deviation $\sigma_0$. Then $\Omega=\omega-\omega_\mathrm{r}$ also has a Gaussian distribution, with mean $\Omega_0\equiv\omega_0-\omega_\mathrm{r}$ and standard deviation $\sigma_0$. Here $\Omega_0$ is the initial frequency detuning, while $\sigma_0$ represents the initial frequency uncertainty. In the locked steady state, $\Omega$ has a Gaussian distribution with zero mean and standard deviation $\sigma_\Omega=\sqrt{D/\tau}$ [Eq.~(\ref{bach})], which in practice is far smaller than $\sigma_0$: frequency synchronization eliminates frequency detuning ($\Omega_0 \rightarrow 0$) and reduces frequency uncertainty ($\sigma_0 \rightarrow \sigma_\Omega$). From these Gaussian distributions, we obtain $S_1(\Omega)=k_\mathrm{B}\ln(\sqrt{2\pi e}\sigma_0)$ and $S_1(\Omega)=k_\mathrm{B}\ln(\sqrt{2\pi e}\sigma_\Omega)$ in the unlocked and locked steady states, respectively. Then
\begin{equation}
\Delta S_1(\Omega)
=k_\mathrm{B}\ln\frac{\sigma_\Omega}{\sigma_0}<0,
\label{elise}
\end{equation}
where the inequality holds under the practical condition $\sigma_\Omega<\sigma_0$. Only the reduction in frequency uncertainty, not the elimination of frequency detuning, contributes to this entropy reduction.

Then the change in the system entropy is 
\begin{equation}
\Delta S_1=\Delta S_1(\psi)+\Delta S_1(\Omega) <0,
\label{moonlight}
\end{equation}
because $p(\theta,\theta_\mathrm{r},\Omega)=p(\psi,\Omega)/(2\pi)=p(\psi)p(\Omega)/(2\pi)$ in both the locked and unlocked steady states and hence $S_1=S_1(\psi)+S_1(\Omega)+k_\mathrm{B}\ln(2\pi)$. $\Delta S_1(\psi)<0$ due to phase alignment and $\Delta S_1(\Omega)<0$ due to frequency uncertainty reduction simply add to reduce the system entropy $S_1$. We can also calculate the mutual information acquired between the two oscillators by phase locking with frequency synchronization, $I=[\Delta S_1(\theta,\Omega)+\Delta S_1(\theta_\mathrm{r})-\Delta S_1]/k_\mathrm{B}$. Using  $\Delta S_1(\theta,\Omega)=\Delta S_1(\theta)+\Delta S_1(\Omega)$ (because $p(\theta,\Omega)=p(\theta)p(\Omega)$ in both the locked and unlocked steady states), $\Delta S_1(\theta_\mathrm{r})=\Delta S_1(\theta)=0$, and Eq.~(\ref{moonlight}), we obtain
\begin{equation}
I =-\frac{\Delta S_1(\psi)}{k_\mathrm{B}}.
\label{waldstein}
\end{equation}

In sum, we have three key findings. First, locking reduces the system entropy $S_1$ through phase alignment, which reduces $S_1(\psi)$, and frequency uncertainty reduction, which reduces $S_1(\Omega)$ [Eq.~(\ref{moonlight})]. Note that locking makes the two oscillator phases jointly more ordered without making either phase individually more ordered. Second, only the reduction in $S_1(\psi)$ contributes to the mutual information acquired between the two oscillators, whereas the reduction in $S_1(\Omega)$ does not [Eq.~(\ref{waldstein})]. This constitutes the first inequality in Eq. (\ref{Appassionata}). Third, the elimination of frequency detuning $\Omega_0$ contributes neither to $\Delta S_1$ nor to $I$. \\

\noindent\textit{\bf Environmental entropy $S_2$ and thermodynamic cost}---We now calculate the heat released into the environment in establishing phase alignment with frequency synchronization, and hence the increase in the environmental entropy $S_2$. To calculate this heat, we first need to find the total effective energy function $H(\psi,\Omega)$ associated with the locking dynamics \cite{Sekimoto,Hatano,Seifert0,Seifert}. As a first step, we seek the effective potential energy $U(\psi)$ associated with the phase-restoring term $-K\sin\psi$ in Eq.~(\ref{pllphase}) that drives $\psi$ toward zero. Since this term itself does not specify the energy scale, we follow Ref.~\cite{HamTimekeeping} to extract $U(\psi)$ from it: we multiply Eq.~(\ref{pllphase}) by a unique constant such that the resulting equation, in the absence of the frequency difference ($\Omega$) term, satisfies the fluctuation--dissipation relation at temperature $T$. That constant is $k_\mathrm{B}T/D$, with which we obtain
\begin{equation}
\frac{k_\mathrm{B}T}{D}(d\psi-\Omega\,dt)
=-\frac{\partial U}{\partial\psi}\,dt
+\sqrt{2\frac{k_\mathrm{B}T}{D}k_\mathrm{B}T}\,dW,
\label{pllenergetic}
\end{equation}
where
\begin{equation}
U(\psi)=-\frac{k_\mathrm{B}T}{D}K\cos\psi.
\label{pllU}
\end{equation}
In the absence of the frequency difference term, Eq.~(\ref{pllenergetic}) indeed satisfies the fluctuation--dissipation relation.

Having found $U(\psi)$, we now seek $H(\psi,\Omega)$. To this end, first set $\Omega$ to zero and omit the noise term to reduce Eq.~(\ref{pllenergetic}) to $-\partial U/\partial\psi = (k_\mathrm{B}T/D)\dot{\psi}$. The left-hand side represents the restoring force and the right-hand side represents the frictional force involving the phase velocity $\dot{\psi}$ ($\psi$ moves in the potential well under friction, like an overdamped Brownian particle). Multiplying both sides by $\dot{\psi}$, we obtain
\begin{equation}
\frac{dU}{dt}
=-\frac{k_\mathrm{B}T}{D}\dot{\psi}^{\,2}
\qquad(\Omega=0).
\label{plldissipationU}
\end{equation}
The decrease in the potential energy is due to frictional dissipation. Let us now restore the frequency difference ($\Omega$) term in Eq.~(\ref{pllenergetic}). With the noise term again omitted, Eq.~(\ref{pllenergetic}) reads $-\partial U/\partial\psi = (k_\mathrm{B}T/D)(\dot{\psi}-\Omega)$, where the left-hand side represents the restoring force and the right-hand side the frictional force, which now involves the phase velocity component $\dot{\psi}-\Omega$, rather than the full phase velocity $\dot{\psi}$. Again, multiplying both sides by $\dot{\psi}$ and using Eq.~(\ref{plldetuning}), we obtain 
\begin{equation}
\frac{dH}{dt}
=-\frac{k_\mathrm{B}T}{D}(\dot\psi-\Omega)^2,
\label{plldissipationH}
\end{equation}
where the total energy finally emerges as
\begin{equation}
H(\psi,\Omega)=U(\psi)
+\frac{k_\mathrm{B}T}{D}\frac{\tau\Omega^2}{2}.
\label{pllH}
\end{equation}
The decrease in the total energy is due to frictional dissipation. Note that the variable $\Omega$ adds an effective kinetic energy, $E(\Omega) \equiv (k_\mathrm{B}T/D)(\tau\Omega^2/2)$, to the potential energy $U(\psi)$ to form the total energy $H(\psi,\Omega)$. The energy functions $U(\psi)$, $E(\Omega)$, and $H(\psi,\Omega)$ derived above are further supported by the stationary probability distributions in the locked steady state: Eqs.~(\ref{mozart}), (\ref{bach}), and (\ref{beethoven}) take the Boltzmann forms $p(\psi)\propto\exp[-U/(k_\mathrm{B}T)]$, $p(\Omega)\propto\exp[-E/(k_\mathrm{B}T)]$, and $p(\psi,\Omega)\propto\exp[-H/(k_\mathrm{B}T)]$, respectively.

Having established the total energy $H$, we now calculate the heat released into the environment and thus the environmental entropy increase $\Delta S_2$ during the locking process. Following the methods of stochastic thermodynamics \cite{Sekimoto,Hatano,Seifert0,Seifert}, we use the first law, $dQ=dw-dH$, where $Q$ is the heat released and $w$ is the work done on the system. Starting from the unlocked steady state, we increase the normalized locking strength $a'=K'/D$ from zero to $a=K/D$ quasistatically, i.e., slowly enough that the joint probability distribution follows Eq.~(\ref{beethoven}) at every step with $a'>0$. The quasistatic work done on the system is $\langle w\rangle=\int_0^a\langle\partial H/\partial a'\rangle da'=\int_0^a\langle\partial U/\partial a'\rangle da'=-k_\mathrm{B}T\ln I_0(a)$. The mean potential energy for a given $a'$ is $\langle U\rangle=-k_\mathrm{B}T\,a'I_1(a')/I_0(a')$ and thus $\Delta\langle U\rangle=-k_\mathrm{B}T\,aI_1(a)/I_0(a)$. Meanwhile, the initial and final mean-square values of $\Omega$ are $\Omega_0^2+\sigma_0^2$ and $\sigma_\Omega^2$, giving $\Delta\langle E\rangle=(k_\mathrm{B}T\tau/2D)(\sigma_\Omega^2-\sigma_0^2-\Omega_0^2)$. Therefore, the environmental entropy increase $\Delta S_2=\langle Q\rangle/T = \left[\langle w\rangle-\Delta\langle U\rangle-\Delta\langle E\rangle\right]/T$ is 
\begin{equation}
\Delta S_2=-\Delta S_1(\psi)
+\frac{k_\mathrm{B}}{2}\left(\frac{\Omega_0}{\sigma_\Omega}\right)^2
+\frac{k_\mathrm{B}}{2}\left[\left(\frac{\sigma_0}{\sigma_\Omega}\right)^2-1\right].
\label{pllcost}
\end{equation}

\noindent\textit{\bf Information thermodynamics}---The three terms in Eq.~(\ref{pllcost}) represent the thermodynamic costs associated with phase alignment, elimination of frequency detuning ($\Omega_0 \rightarrow 0$), and reduction of frequency uncertainty ($\sigma_0 \rightarrow \sigma_\Omega$), respectively, with the latter two corresponding to frequency synchronization.
The first term exactly cancels $\Delta S_1(\psi)$, indicating that phase alignment itself is thermodynamically reversible in the quasistatic limit. This term corresponds to the Landauer cost of acquiring mutual information between the two oscillators [Eq.~(\ref{waldstein})] \cite{HamTimekeeping}. The second term reflects the release of the effective kinetic energy associated with the initial detuning $\Omega_0$. It has no counterpart in $\Delta S_1$. The third term has a counterpart in $\Delta S_1$, namely $\Delta S_1(\Omega)$, but the two do not cancel. Thus, owing entirely to frequency synchronization, $\Delta S_1$ and $\Delta S_2$ do not cancel, rendering the locking process thermodynamically irreversible. Indeed, from Eqs.~(\ref{moonlight}) and (\ref{pllcost}), we obtain
\begin{equation}
\Delta S_1+\Delta S_2
=\frac{k_\mathrm{B}}{2}\left(\frac{\Omega_0}{\sigma_\Omega}\right)^2
+\frac{k_\mathrm{B}}{2}\left[
\left(\frac{\sigma_0}{\sigma_\Omega}\right)^2-1
-2\ln\left(\frac{\sigma_0}{\sigma_\Omega}\right)
\right]>0,
\label{pllirreversible}
\end{equation}
an explicit form of the second inequality in Eq.~(\ref{Appassionata}). Both terms on the right-hand side are nonnegative (they vanish simultaneously only if $\Omega_0=0$ and $\sigma_0=\sigma_\Omega$, a case not considered here). Both arise from frequency synchronization---the first from the detuning elimination and the second from the uncertainty reduction. This irreversibility arising from frequency synchronization can be understood at a more fundamental level: the right-hand side of Eq.~(\ref{pllirreversible}) is precisely $k_\mathrm{B}$ times the Kullback--Leibler divergence \cite{Kullback,Qian2001,Kawai2007,Esposito2011} of the initial frequency distribution from the final one. The irreversibility of quasistatic locking is thus determined entirely by the statistical disparity between the initial and final frequency distributions.

In Eq.~(\ref{pllcost}), the first term represents the cost of acquiring mutual information through phase alignment, whereas the remaining two terms represent the cost of frequency synchronization, which does not itself contribute to mutual information acquisition but is a prerequisite for phase alignment. How large can the cost of laying this groundwork be compared with that of acquiring the information itself? Consider again the earlier 1-GHz PLL example with $D=1~\mathrm{s}^{-1}$, $K=10^5~\mathrm{s}^{-1}$, and $\tau=20~\mu\mathrm{s}$, for which $\sigma_\Omega/2\pi\simeq36$ Hz. Phase alignment [Eq.~(\ref{pllcost}), first term, $-\Delta S_1(\psi)=k_\mathrm{B}I$] incurs a thermodynamic cost of $6.2k_\mathrm{B}$, or 8.9 equivalent bits of entropy, to acquire 8.9 bits of mutual information. Elimination of frequency detuning [Eq.~(\ref{pllcost}), second term] incurs a thermodynamic cost of $4\times10^4k_\mathrm{B}$, or $5.7\times10^4$ equivalent bits of entropy, for an initial detuning of only $\Omega_0/2\pi=10$ kHz (10 ppm of the reference frequency). Reduction of frequency uncertainty [Eq.~(\ref{pllcost}), third term] only adds to this cost. Thus, the thermodynamic cost of laying the dynamical groundwork for acquiring mutual information can be more than $\sim$ 6,400 times that of acquiring the information itself.

As an important aside, once locking is established, maintaining the locked state entails no further net environmental entropy production by the locking dynamics. To see this, we use Sekimoto's formulation of stochastic heat \cite{Sekimoto} and obtain $dQ=-(\partial U/\partial\psi)\circ(d\psi-\Omega\,dt)$ and hence $dS_2/dt=k_\mathrm{B}[(K^2/D)\langle\sin^2\psi\rangle-K\langle\cos\psi\rangle]$. In the locked steady state, the von Mises distribution in Eq.~(\ref{mozart}) gives $(K/D)\langle\sin^2\psi\rangle=\langle\cos\psi\rangle$, and hence $dS_2/dt=0$. We also note that our analysis throughout this paper concerns only the locking dynamics described by Eqs.~(\ref{pllphase}) and (\ref{plldetuning}), not the power dissipation in the actual circuitry implementing these dynamics (e.g., to maintain a constant $K$ in the locked steady state). \\

\noindent\textit{\bf Frequency tuning vs. frequency pulling}---In this paper, we have examined phase locking with frequency synchronization, where feedback-based frequency tuning eliminates the initial frequency detuning, as implemented in PLLs. The Landauer equality is lost in establishing locking, even in the limit of slow locking, but once locking is attained, maintaining it entails no further net environmental entropy production. There is another mechanism of frequency synchronization, in which the intrinsic frequency of our oscillator remains unchanged while its actual oscillation frequency is pulled toward that of the reference, as in injection locking \cite{Adler}. The mathematical structure describing these dynamics is simpler, involving a single stochastic differential equation $d\psi=(\Omega-K\sin\psi)dt+\sqrt{2D}\,dW$ with a single variable $\psi$: unlike in frequency tuning, $\Omega$ remains constant in time. The persistent intrinsic frequency mismatch gives rise to continuous environmental entropy production. Thus, the two mechanisms of frequency synchronization are thermodynamically distinct even in their locked steady states. A quantitative comparison of frequency tuning and frequency pulling is given in the Appendix. 

\clearpage

\nocite{apsrev42Control}
\bibliographystyle{apsrev4-2}
\enlargethispage{2\baselineskip}
\bibliography{references}

\clearpage
\begin{center}
\textbf{Appendix: Frequency pulling and its comparison with frequency tuning}
\end{center}

\noindent Unlike in frequency tuning examined in the main text, in frequency pulling $\Omega \ne0$ remains fixed and $\psi$ is the only dynamical variable, governed by $d\psi=(\Omega-K\sin\psi)dt+\sqrt{2D}\,dW$. The probability distribution and current (in units of $D$) in the locked steady state are
\begin{equation}
p_\mathrm{pull}(\psi)=\frac{1}{Z}\int_0^{2\pi}e^{-bu+a[\cos\psi-\cos(\psi+u)]}\,du, \qquad j_\mathrm{pull}=\frac{1-e^{-2\pi b}}{Z},
\nonumber
\end{equation}
where $b=\Omega/D$ and $Z=2\pi\int_0^{2\pi}e^{-bu}I_0(2a\sin(u/2))\,du$. In the locked steady state, $\psi$ is localized around a nonzero value for $K > |\Omega|$, indicating a finite phase offset between our oscillator and the reference, while the actual oscillation frequency is pulled close to that of the reference but retains a residual offset of $2\pi Dj_\mathrm{pull}$. Despite these offsets, our oscillator inherits the slow phase diffusion constant $D_\mathrm{r}$ of the reference in the strong-locking limit. Using the same definition of stochastic heat as in the main text, we obtain the information thermodynamics of frequency pulling summarized in Table~\ref{tab:tuning-pulling} in comparison with frequency tuning. In frequency pulling, $-\Delta S_1$ during the establishment of locking arises entirely from phase alignment (with the phase offset) and equals $k_\mathrm{B}I$. However, frequency pulling leaves $\Omega$ intact, giving rise to continuous housekeeping entropy production even in the locked steady state.

\begin{table}[h!]
\centering
\caption{\small Frequency tuning vs. frequency pulling. Acronyms and symbols used in the table are as follows. \\ 
\textbullet\ EL: establishment of locking. \\
\textbullet\ SS: locked steady state.\\
\textbullet\ FS1: frequency synchronization (first effect)---elimination of frequency detuning.\\
\textbullet\ FS2: frequency synchronization (second effect)---reduction of frequency uncertainty.\\
\textbullet\ PA: phase alignment.\\
\textbullet\ HK: housekeeping entropy production.\\
\textbullet\ $j(t)$: instantaneous stationary current obtained from $j_\mathrm{pull}$ by replacing $a$ with $a'(t)=K'(t)/D$, which increases from $0$ to $a$ during locking. \\
Both expressions for $\Delta S_2$ for EL are evaluated in the quasistatic limit. For frequency pulling, the expression is accurate up to a finite correction independent of the locking duration (not shown), whereas the integral---the HK term---grows with the locking duration.}
\label{tab:tuning-pulling}
\small
\newcommand{\rowheight}{%
  \vphantom{$\displaystyle
  \frac{k_\mathrm{B}}{2}
  \left[\left(\frac{\sigma_0}{\sigma_\Omega}\right)^2-1\right]$}}
\renewcommand{\arraystretch}{1.5}
\setlength{\tabcolsep}{3pt}
\vspace{3pt}
\begin{tabular}{
@{}
>{\centering\arraybackslash}m{0.176\textwidth}|
>{\centering\arraybackslash\rowheight}m{0.480\textwidth}|
>{\centering\arraybackslash}m{0.316\textwidth}
@{}}
\hline
 & \multicolumn{1}{c|}{\shortstack[c]{
   \rule{0pt}{2.8ex}\textbf{Frequency tuning}\\
   \strut\textbf{(PLL)}}}
 & \multicolumn{1}{c@{}}{\shortstack[c]{
   \rule{0pt}{2.8ex}\textbf{Frequency pulling}\\
   \strut\textbf{(injection locking)}}}\\
\hline
Dynamical variables
 & $\psi,\Omega$
 & $\psi$\\
$\Omega$
 & \shortstack[c]{
   FS1: $\Omega_0\rightarrow 0$ (mean)\\[3pt]
   FS2: $\sigma_0\rightarrow\sigma_\Omega$ (spread)}
 & Fixed\\
$\psi$
 & PA: Uniform $\rightarrow$ localized, zero mean offset
 & PA: Uniform $\rightarrow$ localized, nonzero mean offset\\
$I$ (EL)
 & \mbox{$\displaystyle a\frac{I_1(a)}{I_0(a)}-\ln I_0(a)$\, {\scriptsize (PA)}}
 & \mbox{$\displaystyle\int_0^{2\pi}p_\mathrm{pull}\ln(2\pi p_\mathrm{pull})\,d\psi$\, {\scriptsize (PA)}}\\
$-\Delta S_1$ (EL)
 & \mbox{$k_\mathrm{B}I+k_\mathrm{B}\ln(\sigma_0/\sigma_\Omega)$\, {\scriptsize (PA + FS2)}}
 & \mbox{$k_\mathrm{B}I$\, {\scriptsize (PA)}}\\
$\Delta S_2$ (EL)
 & \mbox{$\displaystyle k_\mathrm{B}I
   +\frac{k_\mathrm{B}}{2}
   \left(\frac{\Omega_0}{\sigma_\Omega}\right)^2
   +\frac{k_\mathrm{B}}{2}
   \left[\left(\frac{\sigma_0}{\sigma_\Omega}\right)^2-1\right]$\, {\scriptsize (PA + FS1 + FS2)}}
   & \mbox{$\displaystyle\sim k_\mathrm{B}I+k_\mathrm{B}\Omega\int_\mathrm{EL}[b-2\pi j(t)]\,dt$\, {\scriptsize (PA + HK)}}\\
    Relation (EL)
 & $k_\mathrm{B}I<-\Delta S_1<\Delta S_2$
 & $k_\mathrm{B}I=-\Delta S_1<\Delta S_2$\\
$\dot S_2$ (SS)
 & $0$
 & \mbox{$k_\mathrm{B}\Omega(b-2\pi j_\mathrm{pull})$\, {\scriptsize (HK)}}\\
\hline
\end{tabular}
\end{table}

\end{document}